\documentclass{sistedes}

\hypersetup{
    colorlinks,
    linkcolor={black!50!black},
    citecolor={blue!50!black},
    urlcolor={blue!80!black}
}
\usepackage{float}
\usepackage[T1]{fontenc}
\usepackage[utf8]{inputenc}
\usepackage{lmodern}
\usepackage[margin=25mm]{geometry}
\usepackage{microtype}
\usepackage{amsmath,amssymb}
\usepackage{graphicx}
\usepackage{booktabs,tabularx,array}
\usepackage{listings}
\usepackage{xcolor}
\usepackage{tikz}
\usetikzlibrary{arrows.meta,positioning,fit,calc,backgrounds}
\usepackage[font=small,labelfont=bf]{caption}
\usepackage{cite}
\usepackage{xurl}

\definecolor{navy}{HTML}{24465C}
\definecolor{teal}{HTML}{1C766F}
\definecolor{pale}{HTML}{EDF5F4}
\definecolor{lightblue}{HTML}{EEF3F8}
\definecolor{ink}{HTML}{243848}
\definecolor{codebg}{HTML}{F4F6F8}
\newcolumntype{Y}{>{\raggedright\arraybackslash}X}
\newcolumntype{P}[1]{>{\raggedright\arraybackslash}p{#1}}
\tikzset{component/.style={draw=navy,fill=lightblue,rounded corners=3pt,
  align=center,minimum height=9mm,font=\small,inner sep=5pt},
  quantum/.style={component,draw=teal,fill=pale},
  data/.style={component,fill=white,dashed},
  flow/.style={-{Latex[length=2.3mm]},thick,draw=navy},
  ret/.style={-{Latex[length=2.3mm]},dashed,draw=teal},
  lab/.style={font=\scriptsize,align=center,fill=white,inner sep=1pt}}
\newcommand{\api}[1]{\texttt{#1}}
\newcommand{\kw}[1]{\texttt{#1}}

\begin{document}
\title{Definition of Quantum Microservices: API Contracts, Reference Architecture, and Cloud Deployment for Hybrid Quantum-Classical Computing}
\titlerunning{Definition of Quantum Microservices}
%
\author{Enrique Moguel\inst{1}\orcidID{0000-0002-4096-1282} \and
Jaime Alvarado-Valiente\inst{1}\orcidID{0000-0003-0140-7788} \and
Javier Romero-Alvarez\inst{1}\orcidID{0000-0002-3162-1446} \and \\ 
Jose García-Alonso\inst{1}\orcidID{0000-0002-6819-0299} 
\and Juan M. Murillo\inst{1}\orcidID{0000-0003-4961-4030}
}
\authorrunning{Moguel et al.}
%
\institute{
Quercus Software Engineering Group, Universidad de Extremadura\\
\email{\{enrique, jaimeav, jromero, jgaralo, juanmamu\}@unex.es}\\
}

\maketitle              

\begin{abstract}
Quantum computing platforms make quantum processors accessible through cloud interfaces, but access to hardware does not in itself provide the abstractions needed to build reusable, interoperable software services. Service-Oriented Quantum (SOQ) positions quantum capabilities as first-class participants in service-oriented systems, offering a foundation for integrating quantum and classical functionality. This technical report translates that perspective into a practical engineering model. We define quantum services and distinguish them from circuits, provider jobs, and microservices; explain how to delimit their functionality and describe their contracts; and propose a reference architecture that separates service interfaces, hybrid execution, provider adaptation, and operational governance. We specify a versioned execution profile, an asynchronous invocation protocol, and explicit result quality, provenance, and resource accounting. A publication procedure combines API specifications with continuous deployment practices. Illustrative examples of quantum sampling, integer factorization, and route optimization show how applications can consume such services without directly managing quantum hardware. Finally, the report identifies the remaining research opportunities needed to move from functional prototypes to dependable quantum service ecosystems.

\end{abstract}

\section{Introduction}
\label{sec:intro}
Quantum computing is increasingly available through remotely accessible processors and simulators. However, the availability of quantum computing as a cloud resource does not automatically make quantum functionality reusable in software-intensive systems. A developer who wants to integrate a quantum optimization, simulation, or sampling capability may still have to formulate a quantum circuit, select a backend, manage credentials, submit jobs, monitor their execution, and interpret the measurements. These responsibilities are often specific to a provider, its software development kit, and the physical characteristics of its hardware. The resulting coupling complicates integration, maintenance, and reuse \cite{Piattini2020}.

Service-Oriented Computing (SOC) addresses a related problem in classical systems by exposing capabilities through explicit contracts and by separating their consumption from their internal realization \cite{soc}. The application of these principles to quantum computing led to Quantum Service-Oriented Computing (QSOC) \cite{qsoc,chapter}. Early experiences with hybrid systems showed that wrapping a quantum circuit in a classical endpoint was possible, but that important service properties were not automatically obtained. Subsequent work developed approaches for describing, generating, deploying, integrating, and orchestrating quantum services. These contributions provide a substantial foundation for engineering rather than merely accessing quantum software.

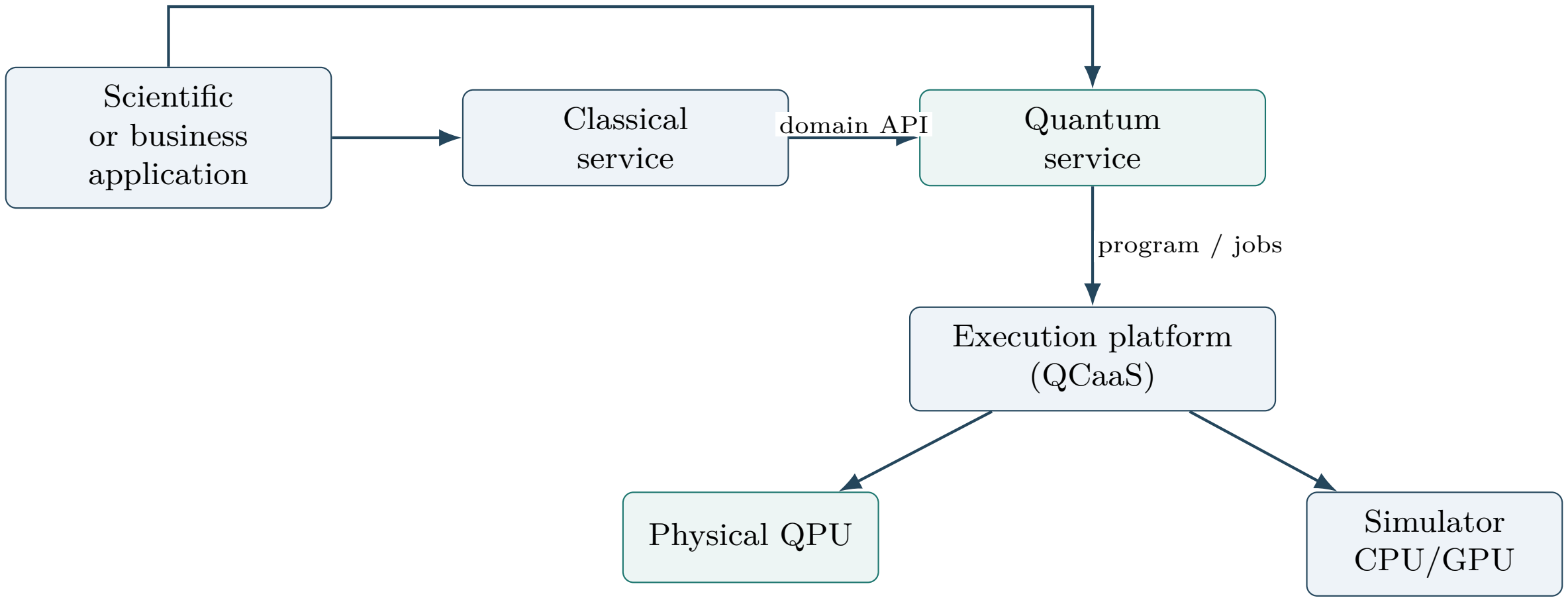
\begin{figure}[!ht]
\centering
\begin{tikzpicture}[node distance=8mm]
\node[component,text width=29mm] (c1) {Scientific or business\\application};
\node[component,text width=29mm,right=13mm of c1] (c2) {Classical\\service};
\node[quantum,text width=31mm,right=13mm of c2] (c3) {Quantum\\service};
\node[component,text width=33mm,below=12mm of c3] (c4) {Execution platform\\(QCaaS)};
\node[quantum,text width=22mm,below left=8mm and 3mm of c4] (qpu) {Physical QPU};
\node[component,text width=22mm,below right=8mm and 3mm of c4] (sim) {Simulator\\CPU/GPU};
\draw[flow] (c1)--(c2);
\draw[flow] (c2)--node[lab,above]{domain API}(c3);
\draw[flow] (c1.north) -- ++(0,6mm) -| (c3.north);
\draw[flow] (c3)--node[lab,right]{program / jobs}(c4);
\draw[flow] (c4)--(qpu);\draw[flow] (c4)--(sim);
\end{tikzpicture}
\caption{SOQ distinguishes a service-level capability from quantum execution infrastructure. Classical and quantum services are peers; direct application-to-quantum-service invocation is also possible. Only the selected backend determines whether a specific execution is physical or simulated.}
\label{fig:concept}
\end{figure}

Service-Oriented Quantum (SOQ) builds upon this research and treats quantum services as peers of classical services, rather than as subordinate operations tied to a particular classical application \cite{soq_position}. In this perspective, a quantum service can be published, discovered, selected, composed, and operated independently of its consumers, as can be seen in Fig. \ref{fig:concept}. This does not imply the elimination of classical infrastructure: classical components often implement the service interface, optimization loop, persistence, and coordination of quantum resources. Rather, the distinction concerns the architectural status and contractual identity of the quantum capability.

The purpose of this report is to provide an operational answer to four questions: \textit{what is a quantum service, what is it useful for, how can it be published, and how can another application access it?} 

To address these questions, we build on the SOQ principles. Therefore, the remainder of this report is structured as follows. Section \ref{sec:background} introduces the conceptual foundations, reviews the most relevant contributions to quantum service engineering, and defines quantum services and their distinguishing features. Section \ref{sec:contract} describes the abstractions and contracts required to specify quantum services, while Section \ref{sec:architecture} proposes a reference architecture for their implementation under the SOQ paradigm. Sections \ref{sec:publication} and \ref{sec:invocation} address the publication and consumption of quantum services, respectively, covering their development, deployment, discovery, and invocation. Section \ref{sec:examples} presents illustrative examples demonstrating how quantum capabilities can be exposed and consumed as services. Finally, Section \ref{sec:discussion} discusses current limitations, future research opportunities, and presents the main conclusions of this report.

\section{Conceptual Foundations, Related Work, and Service Definition}
\label{sec:background}

Quantum Computing as a Service (QCaaS) provides remote access to computing infrastructure. Typically, a user supplies a quantum program, execution parameters, and a device selection, and receives a job identifier or execution result. Such access is essential to quantum computing today, given the specialized nature of QPUs and their operational constraints. Nevertheless, an infrastructure interface differs from an interface that expresses a domain capability. For example, a circuit submission API operates on executable programs, whereas a molecular-energy estimation service could accept a molecular specification and an accuracy requirement. The latter is responsible for translating the problem, coordinating the calculation, and interpreting its result. An introduction to the underlying quantum-computing concepts is provided in \cite{introqc}.

This distinction is not a classification of one approach as inherently better than the other. Expert users may require an infrastructure-level service to retain control over compilation or circuit measurements. Other consumers may benefit from a higher-level domain service that encapsulates those decisions. Both can coexist and be composed under SOQ. As in classical SOC, the relevant degree of abstraction is determined by the responsibility of the service and its intended consumers.

\subsection{Engineering quantum services: research trajectory}

The research on quantum services has progressed from the identification of integration obstacles to proposals for automating the entire service lifecycle. The early work on hybrid quantum--classical services and microservices used concrete problems to assess which benefits of SOC could be retained when quantum programs were made remotely accessible \cite{rough,trials}. The Quantum API Gateway separates clients from provider-specific execution interfaces \cite{gateway}, while subsequent studies identified the technological heterogeneity of QCaaS platforms and proposed integration mechanisms \cite{diversity}.

An important step towards practical service engineering was the use of API specifications to associate quantum functionality with classical endpoints. The OpenAPI-based approach \cite{scaffold} supports the generation of service scaffolding; later approaches combine it with continuous deployment, translation, and containerization techniques \cite{micro}. Related contributions explore the application of DevOps to quantum web services \cite{qdevops}, tutorial-based development and deployment \cite{qtutorial,tutorial24}, and asynchronous interaction through AsyncAPI \cite{apiabstractions}. The work on an enterprise service bus demonstrates integration within existing service-based environments \cite{esb}. The monograph on QSOC and the chapter on development and deployment of quantum services consolidate these findings \cite{book,deploychapter}.

The focus has subsequently extended to the management of resources and the quality of services. Research on Q-Orchestrator and task management proposes load balancing across providers \cite{orch,taskmanager}. Quality-oriented generation investigates how the quality of the generated software and quantum executions can be assessed \cite{qquality}. The QCRAFT line studies quantum circuit scheduling \cite{schedqpu,scheduleprocess,scheduler}, noise-aware execution \cite{noise}, and multiprogramming and utilization \cite{autoscheduler,islands,itpro}. Work on the computing continuum and hybrid deployment cost investigates where components should execute \cite{mincost,continuum}, while AI-driven resource optimization explores adaptive decision mechanisms \cite{aischeduler}. These studies motivate the separate treatment of logical service operations and physical execution jobs. More recent work on circuit packaging and qubit reuse further illustrates that several logical workloads may share physical resources \cite{islands26,reuse,pack}.

Developers also need tools that connect the design of quantum functionality to its publication and maintenance. Quirk+, QCRAFT Quantum Developer Interface, and collaborative approaches explore visual development, shared editing and deployment \cite{quirkplus,qdi,collabtool,collabarch}. Mutation testing contributes to evaluating implementations \cite{qumus}, while guidelines for quantum experiments address reproducibility (Section~\ref{sec:publication}). The QSE research agendas \cite{roadmap2020,challenges2024,roadmap} and the SOQ paradigm contextualize this body of work within the wider research agenda. The software-engineering perspective is also articulated in recent community contributions \cite{crisis}. Regional surveys also document the development of quantum software engineering in Latin America \cite{latam}.

\subsection{Relationship to complementary architectural approaches}

The emergence of SOQ is part of a broader exploration of hybrid software architectures. Table~\ref{tab:related} identifies complementary research directions and the engineering decisions addressed by this report. These approaches are not mutually exclusive: a service can be generated from an API description, deployed using a topology model, and implemented internally as a workflow involving multiple execution platforms.

\begin{table}[!ht]
\centering\small
\caption{Complementary approaches to quantum service engineering.}
\label{tab:related}
\begin{tabularx}{\linewidth}{P{.23\linewidth}YY}
\toprule
Approach & Contribution & Focus of this report \\
\midrule
Model-driven QSOC \cite{kumara} & Hybrid application models & Functional boundaries and service contracts \\
TOSCA4QC \cite{tosca} & Deployment topologies and orchestration & Selection and versioning of execution profiles \\
Workflow modeling; Quokka \cite{qworkflow,quokka} & Workflow-based quantum and variational applications & Invocation, lifecycle, and result semantics \\
QFaaS \cite{qfaas} & Serverless execution of quantum functions & Durable operations beyond request lifetime \\
Qubernetes \cite{qkubernetes} & Cloud-native hybrid resource abstractions & Separation of application state and remote QPU jobs \\
QCaaS reference architecture \cite{referencearch} & Organization of quantum cloud components & Domain interfaces and consumption commitments \\
Quantum operating system \cite{qos} & Management of quantum execution resources & Service-level policies and accounting \\
\bottomrule
\end{tabularx}
\end{table}

\subsection{What Is a Quantum Service?}
\label{sec:definition}

In line with the definition and principles introduced by SOQ \cite{soq}, we define a \emph{quantum service} as an independently addressable, modular software capability that encapsulates quantum or hybrid quantum--classical computation and exposes its functionality through a well-defined contract. The contract identifies the inputs, the expected result, the admissible execution conditions, and the quality and resource information necessary for its consumption. Its implementation manages or delegates the classical and quantum operations required to provide the capability.

A quantum service is therefore defined by the functionality that the consumer can use, not by the programming language, physical processor, or deployment technology employed to implement it. The quantum service can be an expert-oriented circuit execution facility or a higher-level capability such as quantum-enhanced route optimization. Both have a service identity that is independent of the particular invocation and, where the contract permits, of the backend executing it.

A \emph{quantum microservice} is a quantum service engineered as an independently evolvable and deployable unit, with a bounded responsibility. Microservices require architectural and lifecycle autonomy; placing an HTTP wrapper around a quantum circuit does not establish that autonomy. The execution of its quantum component can depend on a shared QPU, remote scheduler, simulator, or orchestration platform. The autonomy concerns the software service, not ownership of quantum hardware. Related studies of quantum-program abstractions and modularity inform the separation between a capability and its implementation \cite{abstractions_taxonomy,abstractions}.

Quantum services support the encapsulation of quantum expertise, integration of capabilities into existing applications, composition of hybrid workflows, reuse across consumers, and independent evolution of implementations. They also provide an appropriate boundary at which execution constraints, costs, and quality requirements can be expressed. These advantages are conditional on the implementation actually respecting its contract. They are distinct from claims of a computational quantum advantage.

\subsection{Service identity and execution}

Table~\ref{tab:entities} distinguishes elements that are often conflated. The distinction is especially important when jobs are asynchronous or physical resources are shared. A service has a stable identity; a request creates an operation; an operation may invoke several algorithms or jobs; and a provider job can, with multiprogramming, contain portions of several logical operations.

\begin{table}[!ht]
\centering\small
\caption{Service-level and execution-level concepts.}
\label{tab:entities}
\begin{tabularx}{\linewidth}{P{.25\linewidth}Y}
\toprule
Concept & Meaning \\
\midrule
Quantum service & Contract-bound capability, consumable by independent clients. \\
Microservice & Service with bounded responsibility and independent evolution and deployment. \\
Operation & An accepted invocation, identified and tracked until termination. \\
Algorithm / workflow & Procedure implementing the capability, possibly with iterative classical control. \\
Circuit / program & Executable description of quantum operations. \\
Provider job / task & Unit submitted to and identified by execution infrastructure. \\
Backend & Physical QPU or simulator where a program executes. \\
\bottomrule
\end{tabularx}
\end{table}

A quantum service may support different execution modes. An ideal simulator models a quantum algorithm on classical resources; a noisy simulator includes a specified noise model; and a physical QPU performs computation on quantum hardware. A service may also provide a permitted classical alternative. These modes must be distinguished in both the execution policy and the result. A simulated result is not evidence that a physical QPU has been used, and a classical fallback must not be reported as quantum execution.

An HTTP/JSON API transports classical information. It can describe a desired state or circuit, including unitary operations that generate superposition or entanglement, but it does not transmit a physical quantum state. For instance, oracle generation can translate higher-level relations into quantum operations \cite{oracle}. Conversely, a measured distribution is a classical description of outcomes, not a reconstruction of an arbitrary quantum state. This distinction prevents a contract from promising inaccessible information.

\section{Describing a Quantum Service}
\label{sec:contract}

A service contract must allow a consumer to understand what functionality is offered and how it can be invoked. In conventional web services, OpenAPI describes HTTP operations, request/response structures, and security schemes. AsyncAPI describes message-driven interfaces. These specifications are suitable foundations for quantum services because their external interactions can use classical protocols \cite{oas}. They do not, on their own, express the quantum functionality, admissible hardware, shot budgets, or interpretation of results.

Previous work on quantum service generation extended OpenAPI with metadata that links an operation to quantum code and a provider \cite{openapi}. In particular, \kw{x-quantumCode} associates the service with a circuit or source artifact, while \kw{x-quantumProvider} identifies the intended provider in the generation process. The asynchronous approach links the API specification to quantum logic and uses AWS Lambda to notify the service when results are ready \cite{apiabstractions}. These are research-prototype extensions, not standard OpenAPI or AsyncAPI fields.

The proposed contract separates four concerns: the \emph{functional specification}, which defines input and result semantics; the \emph{interaction specification}, which defines HTTP operations or messages and lifecycle; the \emph{execution profile}, which determines admissible models, artifacts, and execution policies; and the \emph{deployment specification}, which fixes the implementation, dependencies, and environment. The first three are visible to the consumer at an appropriate level of abstraction. Deployment configuration contains implementation details, including credentials references, that should not be exposed publicly. This separation is consistent with research on explicit traceability between requirements, variability, and hybrid architectures \cite{traceable}.

\subsection{Execution profiles}

A profile represents a versioned realization of the capability. It describes the computational model, supported input sizes, modes, algorithm version, admissible parameters, and their semantics. It may also declare hardware requirements and compatible backends. A provider-neutral service need not claim universal portability; it can advertise different implementations under the same functional contract when their outputs satisfy the stated semantics.

The profile mechanism is useful because different models of quantum computing require different controls. A gate-based profile may express qubit requirements, measurement ordering, circuit constraints, shot allocation, and supported compilation settings. An annealing profile instead describes a QUBO or Ising model, embedding, reads, and annealing parameters. An analog profile may specify geometry, controls, timing constraints, and observables. A hybrid variational profile additionally describes the optimizer, termination criteria, and the budget shared across iterations. The contract envelope remains uniform while the requirements remain model-specific.

A simple example of the proposed manifest is shown in Listing~\ref{lst:manifest}. It can be incorporated into an OpenAPI document as a vendor extension or maintained as a separately versioned descriptor. It is not understood by an unmodified code generator. The artifact digest is a placeholder for a value calculated at build time.

\begin{lstlisting}[caption={Illustrative SOQ capability manifest (proposed extension).},label={lst:manifest}]
x-quantum-service:
  contractVersion: "1.0"
  serviceId: bell-sampler
  serviceVersion: "1.0.0"
  profiles:
    - id: bell-ideal-v1
      model: gate
      modes: [ideal-simulator]
      artifact: artifacts/bell.qasm
      artifactSha256: "<digest computed at build time>"
      bitOrder: "c[1]c[0]"
      maxShots: 1024
  lifecycle: durable-operation-v1
  resultSemantics: typed-domain-result-v1
\end{lstlisting}

The API, service, profile, and artifact have distinct identities and versions. Updating an SDK or recompiling a circuit may not change the service's external semantics, but changing its units, result meaning, or bit ordering can break compatibility even if the JSON structure is unchanged. An accepted operation must retain the versions resolved at acceptance.

\subsection{Request and result semantics}

The consumer supplies domain input and an execution policy. The policy selects a supported profile, a requested execution mode, its parameters, and permitted alternatives. Limits may include the maximum total number of shots, attempts, classical evaluations, elapsed time, and expenditure. A client may express a quality target, such as a minimum confidence or a feasibility criterion, instead of selecting hardware-specific implementation settings. These limits and targets must be evaluated against the profile's advertised capabilities.

\begin{table}[!ht]
\centering\small
\caption{Proposed common execution envelope and result metadata. Domain schemas remain service-specific.}
\label{tab:envelope}
\begin{tabularx}{\linewidth}{P{.26\linewidth}Y}
\toprule
Field & Meaning \\
\midrule
\kw{serviceVersion}, \kw{input} & Contract version and domain-specific request. \\
\kw{execution.profile} & Published realization and parameter semantics. \\
\kw{execution.mode}, \kw{fallbacks} & Requested mode and explicitly authorized alternatives. \\
\kw{parameters}, \kw{limits} & Profile-specific controls and operation-wide resource bounds. \\
\kw{qualityTarget} & Observable criterion and desired level or condition. \\
\midrule
\kw{outcome}, \kw{value} & Whether the target was satisfied; typed domain result when available. \\
\kw{quality} & Metric, test, uncertainty estimate, and observed evidence. \\
\kw{execution}, \kw{provenance} & Effective mode/backend, versions, job references and relevant calibration information. \\
\kw{usage} & Logical samples, physical and simulated shots, jobs, time, and cost when available. \\
\bottomrule
\end{tabularx}
\end{table}

For stochastic results, the contract must distinguish the type of observable from the desired statistical precision. Measurement counts or expectations may be accompanied by sample size, uncertainty estimates, and information on error mitigation when available. A quality target is not automatically a guarantee: error mitigation can incur substantial overhead, and increasing shots primarily decreases statistical sampling error rather than systematically restoring hardware fidelity \cite{mitigation,noisequality}. A valid response can therefore state that a target was not reached. Such information is necessary for downstream consumers to decide whether to reuse, repeat, or reject a result.

\section{Reference Architecture}
\label{sec:architecture}

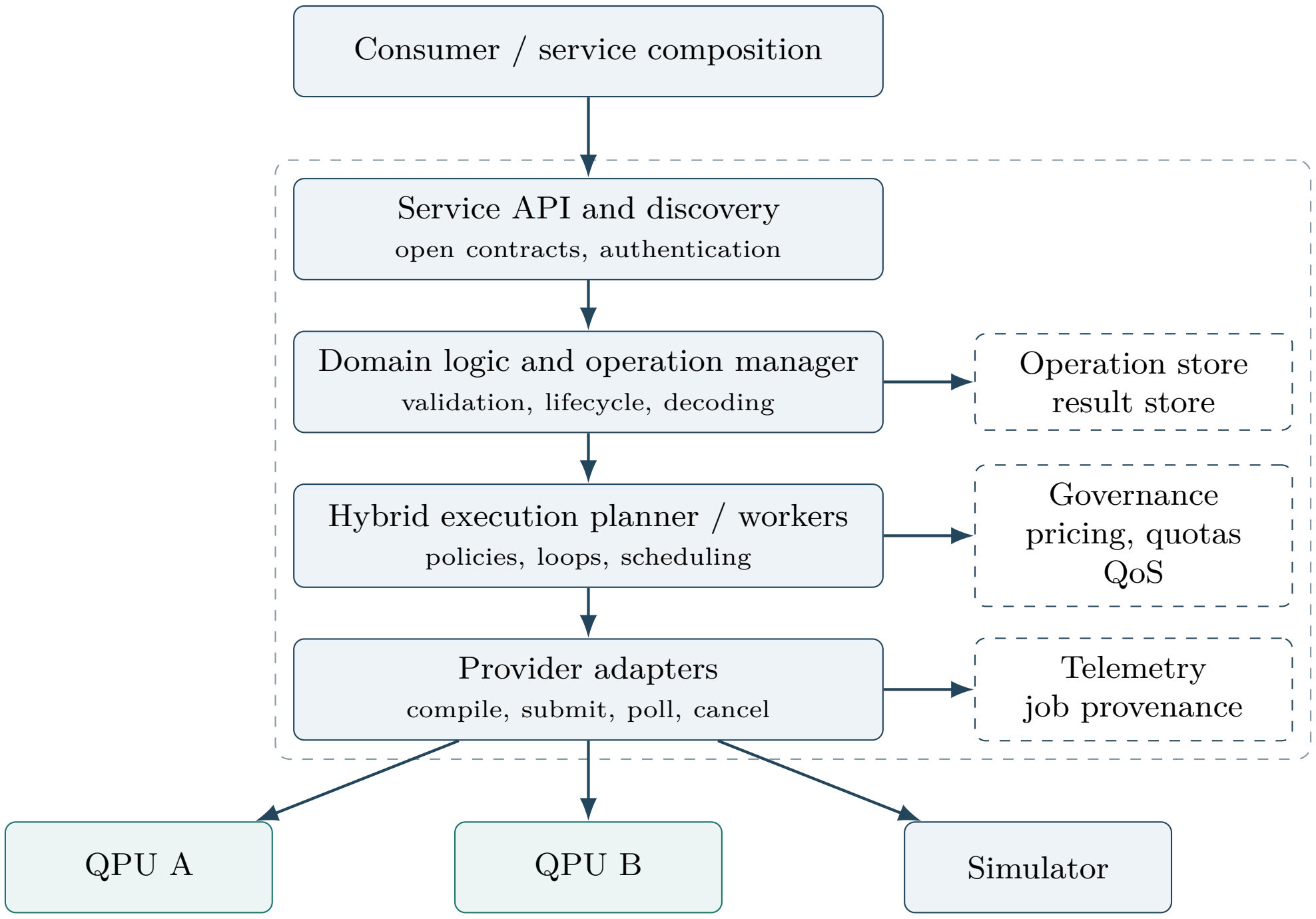
\begin{figure}[!ht]
\centering
\begin{tikzpicture}[node distance=5mm]
\node[component,text width=55mm] (client) {Consumer / service composition};
\node[component,text width=55mm,below=8mm of client] (api) {Service API and discovery\\\scriptsize open contracts, authentication};
\node[component,text width=55mm,below=of api] (dom) {Domain logic and operation manager\\\scriptsize validation, lifecycle, decoding};
\node[component,text width=55mm,below=of dom] (orch) {Hybrid execution planner / workers\\\scriptsize policies, loops, scheduling};
\node[component,text width=55mm,below=of orch] (adapt) {Provider adapters\\\scriptsize compile, submit, poll, cancel};
\node[quantum,text width=23mm,below left=8mm and 2mm of adapt] (a) {QPU A};
\node[quantum,text width=23mm,below=8mm of adapt] (b) {QPU B};
\node[component,text width=23mm,below right=8mm and 2mm of adapt] (sim) {Simulator};
\node[data,text width=28mm,right=9mm of dom] (state) {Operation store\\result store};
\node[data,text width=28mm,right=9mm of orch] (gov) {Governance\\pricing, quotas\\QoS};
\node[data,text width=28mm,right=9mm of adapt] (tele) {Telemetry\\job provenance};
\foreach \x/\y in {client/api,api/dom,dom/orch,orch/adapt,adapt/a,adapt/b,adapt/sim}{
 \draw[flow] (\x)--(\y);}
\draw[flow] (dom)--(state);\draw[flow] (orch)--(gov);\draw[flow] (adapt)--(tele);
\begin{scope}[on background layer]
 \node[draw=navy!55,dashed,rounded corners=4pt,fit=(api)(dom)(orch)(adapt)(state)(gov)(tele),inner sep=5pt] (boundary) {};
\end{scope}
\end{tikzpicture}
\caption{Reference architecture for a quantum or hybrid service.}
\label{fig:architecture}
\end{figure}

The reference architecture in Fig.~\ref{fig:architecture} operationalizes the SOQ service definition. The functionality belongs to the service, while the platform provides capabilities for implementing and operating it. This distinction permits independent evolution of a service and its execution infrastructure.

The service interface exposes discovery, invocation, progress, and results. Its role is to validate the request and negotiate or reject unsupported service conditions, not to perform a long quantum execution within an HTTP handler. Domain logic constructs the problem representation and interprets outputs. The operation manager persists the request, its state, selected profile, remaining budget, references to execution jobs, and terminal outcome.

A hybrid planner determines which steps execute classically and which require quantum resources. It may be part of the service implementation or shared infrastructure. Workers perform potentially long-running computations and communicate with provider adapters. An adapter translates a plan into a valid provider submission, records the backend job identifier, and converts provider responses to common lifecycle and result representations. It must not pretend that every provider supports identical scheduling or cancellation semantics. In particular, an adapter declares capabilities such as supported circuit features, execution modes, constraints, and mechanisms available to retrieve jobs.

Persistent state separates the lifetime of an operation from an individual process or request. A durable queue or transactional outbox can ensure that an operation recorded as accepted is not lost before work is enqueued. If a submission response is lost, the worker must reconcile its local operation with provider-side jobs before retrying; API-level idempotency alone cannot guarantee exactly-once physical execution. The system should store results and usage separately from transient worker processes.

Governance is cross-cutting. It provides policies for authorization, quotas, budget reservation, backend selection, and the assessment of commitments. Telemetry supplies actual execution evidence and supports the comparison of anticipated and observed behavior. These responsibilities can be integrated with the gateway and orchestration tools reviewed in Section~\ref{sec:background} and with quality-engineering approaches \cite{quality}, rather than requiring a monolithic implementation.

\subsection{Mapping the architecture to existing technologies}

A possible classical realization uses an HTTP API (e.g., a Python web framework), a relational operation store, a message queue, workers, and a container registry. Such technologies can support the service lifecycle independently of any specific QPU. Provider adapters then use their respective SDKs and execution interfaces. For instance, IBM Quantum documents job, batch, and session modes; Amazon Braket exposes a task API; Azure Quantum provides workspace jobs \cite{ibm,aws,azure}. These mechanisms are not interchangeable. The adapter may need to translate an operation into one or more jobs or sessions and handle provider-specific job identifiers, status codes, billing units, and limits.

If a service compiles quantum programs, language standards such as OpenQASM provide useful program-level representations \cite{qasm}. They do not by themselves guarantee portable semantics across hardware or computation models. Translation and validation remain necessary. Similarly, cloud-native deployment can scale API handlers and classical workers, but adding containers does not automatically increase QPU availability. Resource-aware orchestration must account for the actual capacity of external providers.

\section{Publishing a Quantum Service}
\label{sec:publication}

\subsection{Design and deployment process}

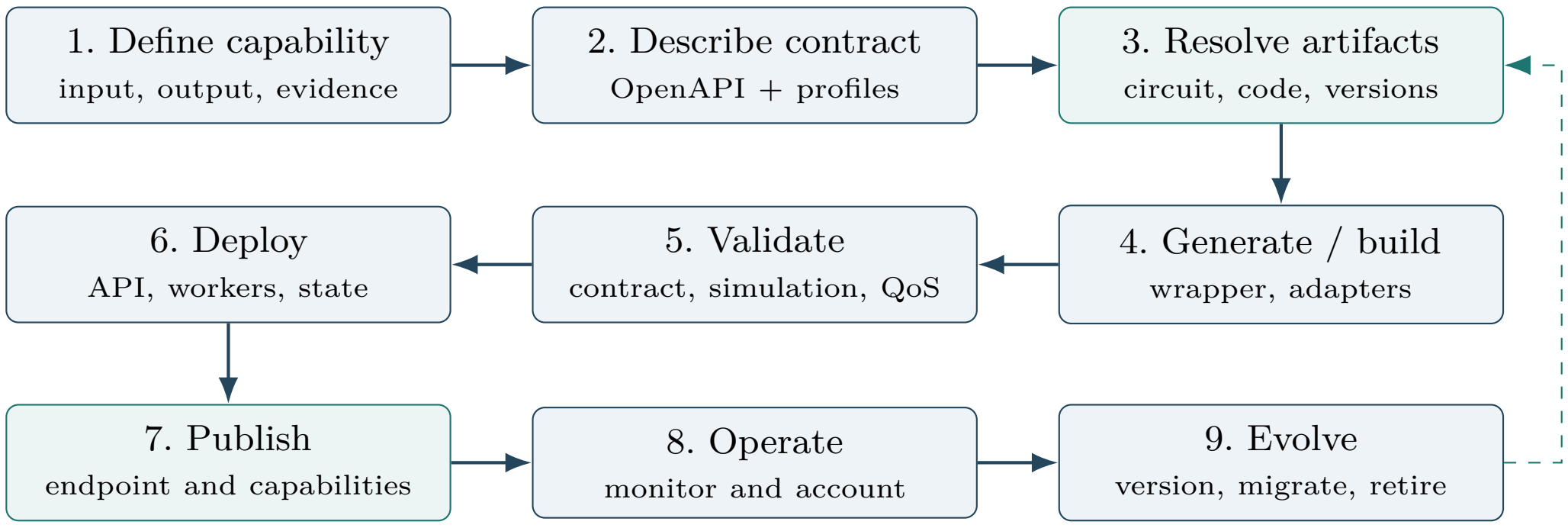
\begin{figure}[!ht]
\centering
\begin{tikzpicture}[node distance=7mm]
\node[component,text width=35mm] (d) {1. Define capability\\\scriptsize input, output, evidence};
\node[component,text width=35mm,right=of d] (p) {2. Describe contract\\\scriptsize OpenAPI + profiles};
\node[quantum,text width=35mm,right=of p] (c) {3. Resolve artifacts\\\scriptsize circuit, code, versions};
\node[component,text width=35mm,below=of c] (gen) {4. Generate / build\\\scriptsize wrapper, adapters};
\node[component,text width=35mm,left=of gen] (test) {5. Validate\\\scriptsize contract, simulation, QoS};
\node[component,text width=35mm,left=of test] (deploy) {6. Deploy\\\scriptsize API, workers, state};
\node[quantum,text width=35mm,below=of deploy] (pub) {7. Publish\\\scriptsize endpoint and capabilities};
\node[component,text width=35mm,right=of pub] (obs) {8. Operate\\\scriptsize monitor and account};
\node[component,text width=35mm,right=of obs] (evo) {9. Evolve\\\scriptsize version, migrate, retire};
\draw[flow] (d)--(p);\draw[flow] (p)--(c);\draw[flow] (c)--(gen);
\draw[flow] (gen)--(test);\draw[flow] (test)--(deploy);\draw[flow] (deploy)--(pub);
\draw[flow] (pub)--(obs);\draw[flow] (obs)--(evo);
\draw[ret] (evo.east) -- ++(5mm,0) |- (c.east);
\end{tikzpicture}
\caption{Proposed lifecycle for publishing a quantum capability. The workflow preserves traceability between the domain definition, API, execution artifact, deployed service, and observed behavior.}
\label{fig:publication}
\end{figure}

Publication comprises more than exposing a URL. It includes defining the capability, creating its implementation, preparing the execution environment, and providing the information needed by prospective consumers. Existing OpenAPI and continuous deployment research supplies a foundation for automating several of these activities \cite{workflow,cd}. Fig.~\ref{fig:publication} extends that process with operational validation, profile publication, and observability.

The first step is the definition of the functionality and the quantum implementation. The developer identifies an algorithm, fixes its supported instances and parameters, and determines the expected results and validation criteria. The implementation can be composed visually, developed in an SDK, or described in a compatible intermediate language. The second step is the API specification. The developer describes the service endpoints, defines the domain and execution schemas, and associates a versioned execution artifact with each supported profile.

Next, the service implementation is generated or developed manually. This includes the interface, classical business logic, and the communication with the relevant execution platforms. The OpenAPI-based research prototype associates source code or a Quirk circuit with an operation and uses an extended generator to produce a service implementation. The approach can be combined with translation mechanisms when adapting to different providers. A practical starting point is the accompanying \emph{quantumDeployment} repository,\footnote{\url{https://github.com/EnriqueMoguelUEx/quantumDeployment}. The workflow is referenced as a historical development artifact; a compatible commit and dependency set must be selected for reproduction.} which illustrates generating and deploying quantum services using an API specification and a GitHub Actions workflow. The published laboratory package provides an additional reproducibility reference \cite{archive}. This report does not claim that the historical workflow implements the proposed operation lifecycle or that it has been run against the current SDKs.

The build resolves the source artifact and dependencies to known versions, records a content digest, and produces an independently identifiable deployment artifact. Tests evaluate API conformance, domain validation, known simulator behavior, adapter functionality and failure handling. A physical profile additionally needs tests on the declared hardware and an appropriate noise characterization. The API, operation store, and execution workers are then provisioned with the required configuration, credentials, and limits. Finally, the service is published with its versioned descriptor, available profiles, interaction contract, terms of use, and documentation. Swagger UI or an API client can be used to explore an OpenAPI-described service. Experiments should preserve the implementation and execution information needed for reproducibility \cite{lab}.

\subsection{A minimal circuit-to-service example}

\begin{figure}[!ht]
\centering
\begin{tikzpicture}[x=1.15cm,y=.9cm]
\node[anchor=east] at (0,1) {$q_0:\ |0\rangle$};
\node[anchor=east] at (0,0) {$q_1:\ |0\rangle$};
\draw[thick,navy] (0,1)--(4.7,1);
\draw[thick,navy] (0,0)--(4.7,0);
\node[quantum,minimum width=7mm,minimum height=7mm,inner sep=1pt] at (1,1) {$H$};
\draw[thick,navy] (2,1)--(2,0);
\fill[navy] (2,1) circle(2.4pt);
\draw[thick,navy,fill=white] (2,0) circle(3.7mm);
\draw[navy,thick] (1.7,0)--(2.3,0) (2,-.37)--(2,.37);
\foreach \y in {0,1}{
 \node[component,minimum width=7mm,minimum height=7mm,inner sep=1pt] at (3.4,\y) {$M$};}
\node[anchor=west,font=\small] at (4.7,1) {$c_0$};
\node[anchor=west,font=\small] at (4.7,0) {$c_1$};
\end{tikzpicture}
\caption{Quantum logic of the illustrative Bell sampling service. The service returns classical measurements; correlated measurements in a single basis alone do not certify entanglement.}
\label{fig:bell}
\end{figure}
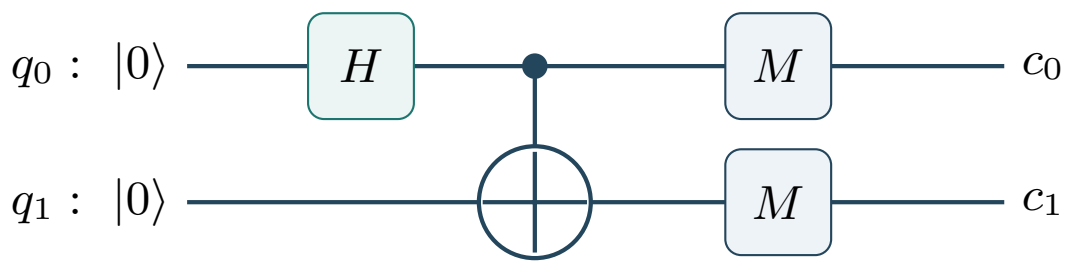

Consider a simple sampling capability built from a Bell-state preparation circuit (Fig.~\ref{fig:bell}). The quantum logic first applies a Hadamard gate to one qubit and then a controlled NOT, followed by measurements of both qubits. An ideal simulation produces correlated classical outcomes, $00$ and $11$, with equal probability. A useful service contract can expose the requested sample count and return counts with execution provenance. The client does not need to construct the circuit on every call.

\begin{lstlisting}[caption={OpenQASM 3 circuit artifact for the Bell sampler.}]
OPENQASM 3.0;
include "stdgates.inc";
qubit[2] q;
bit[2] c;
h q[0];
cx q[0], q[1];
c = measure q;
\end{lstlisting}

Listing~\ref{lst:manifest} associates this implementation with an ideal-simulator profile. A physical-QPU realization would require a separately validated profile that specifies device compatibility and its uncertainty semantics. The service identity can remain unchanged as long as the consumer-facing contract is preserved and the execution mode is disclosed. A concise OpenAPI path and schema example is provided in Appendix~\ref{app:openapi}.

\section{Accessing and Consuming Quantum Services}
\label{sec:invocation}

\subsection{Discovery and invocation protocol}

A client first identifies the service through its descriptor, either from a service registry or a known endpoint. The published descriptor allows the client to select a version, an admissible input, and an execution profile. Where the requested computation is potentially long-running, a service can follow an asynchronous request-and-reply model even if all interactions are HTTP. Table~\ref{tab:operations} specifies the proposed operations. For short and bounded tasks a synchronous interface may also be provided, provided that its semantics and limitations are clear.

\begin{table}[!ht]
\centering\small
\caption{Proposed REST resources for durable quantum service operations. Paths are relative to \api{/v1}.}
\label{tab:operations}
\begin{tabularx}{\linewidth}{P{.47\linewidth}Y}
\toprule
Method and resource & Purpose \\
\midrule
\api{GET /services/\{id\}} & Service metadata, versions and execution profiles. \\
\api{POST /services/\{id\}/invocations} & Validate request; create operation and return \api{202 Accepted}. \\
\api{GET /operations/\{id\}} & Retrieve state, revision, errors and progress if available. \\
\api{GET /operations/\{id\}/result} & Retrieve the typed result after successful technical completion. \\
\api{POST /operations/\{id\}/cancellation} & Request cancellation; state confirms the effective outcome. \\
\bottomrule
\end{tabularx}
\end{table}

On acceptance, the implementation persists the operation before acknowledging it. An HTTP \api{202 Accepted} response indicates acceptance for processing, not successful completion \cite{http}. A \api{Location} header points to the operation resource and an optional \api{Retry-After} header advises when polling should resume; it is not a completion-time guarantee. The client may alternatively subscribe to asynchronous notifications when an event interface is supported.

\begin{figure}[!ht]
\centering
\begin{tikzpicture}[x=1cm,y=1cm]
\foreach \x/\name in {0/Client,4.0/Quantum service,8.0/Execution backend}{
 \node[component,text width=28mm] at (\x,0) (h\x) {\name};
 \draw[navy!45,dashed] (\x,-.55)--(\x,-7.15);}
\draw[flow] (0,-1)--node[lab,above]{GET descriptor}(4,-1);
\draw[ret] (4,-1.45)--node[lab,above]{profiles, contract}(0,-1.45);
\draw[flow] (0,-2)--node[lab,above]{POST invocation}(4,-2);
\node[lab,anchor=west,text=navy] at (4.08,-2.36) {persist operation};
\draw[ret] (4,-2.8)--node[lab,above]{202 + operation URI}(0,-2.8);
\draw[flow] (4,-3.35)--node[lab,above]{submit program / parameters}(8,-3.35);
\draw[ret] (8,-3.85)--node[lab,above]{provider job ID}(4,-3.85);
\draw[flow] (0,-4.45)--node[lab,above]{GET operation}(4,-4.45);
\draw[ret] (4,-4.9)--node[lab,above]{QUEUED / RUNNING}(0,-4.9);
\draw[ret] (8,-5.45)--node[lab,above]{measurements / result}(4,-5.45);
\node[lab,anchor=west,text=navy] at (4.08,-5.78) {decode, validate, account};
\draw[flow] (0,-6.25)--node[lab,above]{GET result}(4,-6.25);
\draw[ret] (4,-6.75)--node[lab,above]{domain result + evidence}(0,-6.75);
\end{tikzpicture}
\caption{Asynchronous invocation sequence (successful path). The service persists its own operation identity, independently of the identifiers returned by the execution backend. A hybrid implementation can repeat the provider interaction as required.}
\label{fig:sequence}
\end{figure}
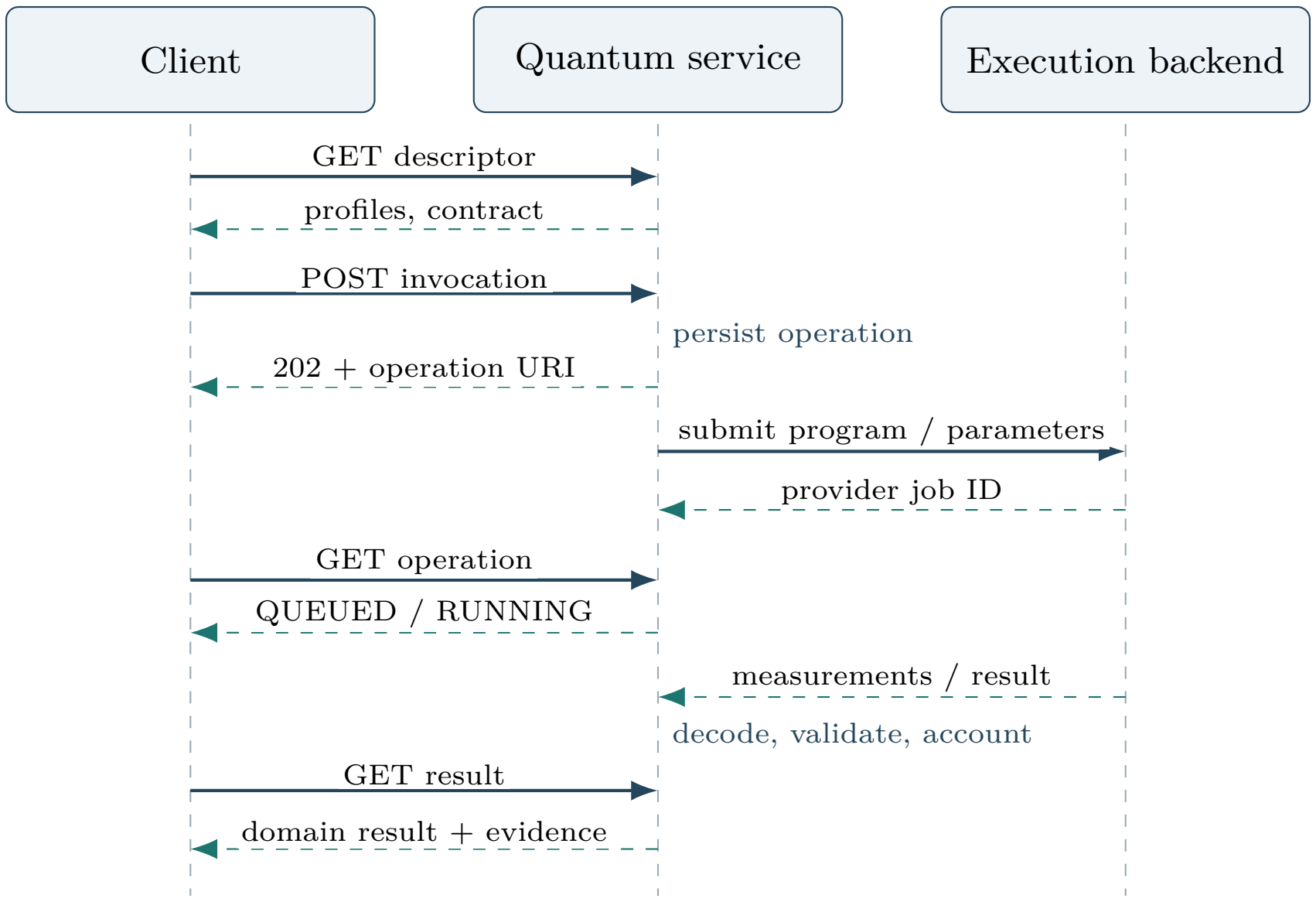

Fig.~\ref{fig:sequence} illustrates the interactions. The service can submit one or several execution jobs after acceptance. The client need not become responsible for the internal scheduling of such jobs or directly access the provider using its own SDK.

\subsection{Lifecycle, errors, retries and cancellation}

A reference lifecycle includes \api{ACCEPTED}, \api{PLANNING}, \api{QUEUED}, \api{RUNNING}, \api{POSTPROCESSING}, and \api{SUCCEEDED}. The service may omit phases that are not applicable; a hybrid operation can also re-enter planning or running phases as successive iterations are scheduled. Alternative terminal states include \api{FAILED}, \api{CANCELLED}, and \api{EXPIRED}. State updates increase an operation revision so that clients can recognize stale observations and duplicate events. On technical completion, \api{SUCCEEDED} indicates that the procedure terminated normally; the result's \api{outcome} distinguishes \api{SATISFIED} from \api{INCONCLUSIVE}. An unresolved objective is not equivalent to a failure of the service infrastructure.

An operation-level idempotency key protects the consumer against repeated submission after a network failure. The implementation scopes the key to the authenticated consumer and service, checks a canonical request fingerprint, and returns the existing operation when the same key and request are repeated. Reusing the key for a different request generates a conflict (HTTP 409). The retention period must be declared. Physical execution may still be duplicated if the provider submission is not idempotent and its response is lost; reconciliation and explicit accounting are therefore essential.

A cancellation request is asynchronous. A provider may be unable to stop a physical job that is already executing, and charges incurred before cancellation remain relevant. The operation manager records cancellation intent, attempts to stop additional work, and confirms the terminal outcome only when the effective status is known. HTTP request errors may use Problem Details \cite{problem}; a successful status inquiry about a failed operation still returns an HTTP success code with an operation state of \api{FAILED}. When a result is not yet available, the results endpoint returns a documented non-success response (e.g., 409) with a link to the current operation state.

For event-driven consumption, AsyncAPI can specify operation status notifications \cite{aas}. Events include an event identifier, operation identifier, revision, and current state. Because delivery may be repeated or delayed, consumers deduplicate events and compare revisions; the persistent HTTP operation resource is the canonical state. Sensitive inputs and provider credentials are not included in public notifications.

\subsection{Example request}

Listing~\ref{lst:request} demonstrates a request to the Bell sampling service, with a fixed service version and an explicitly selected educational simulator profile. The host is illustrative and not an active endpoint. A typical response identifies the operation.

\begin{lstlisting}[caption={Consumer request and acknowledgement.},label={lst:request}]
POST /v1/services/bell-sampler/invocations
Host: quantum.example.org
Authorization: Bearer <access-token>
Content-Type: application/json
Idempotency-Key: demo-bell-001

{
  "serviceVersion": "1.0.0",
  "input": {},
  "execution": {
    "profile": "bell-ideal-v1",
    "mode": "ideal-simulator",
    "parameters": {"shots": 1024},
    "fallbacks": [],
    "limits": {"maxTotalShots": 1024, "maxAttempts": 1}
  }
}

HTTP/1.1 202 Accepted
Location: /v1/operations/op-bell-001
Retry-After: 2

{"operationId":"op-bell-001","state":"ACCEPTED","revision":1}
\end{lstlisting}

After acceptance, the application follows the operation URI using an authenticated GET request. Listing~\ref{lst:consume} illustrates how a consumer can submit a request stored in \api{request.json}, inspect the operation status, and retrieve the result once the operation has reached \api{SUCCEEDED}. The environment variables and operation URI are placeholders for the credentials and location returned by a deployed instance.

\begin{lstlisting}[language=bash,caption={Command-line consumption of the illustrative service.},label={lst:consume}]
BASE=https://quantum.example.org
curl -i -X POST "$BASE/v1/services/bell-sampler/invocations" \
  -H "Authorization: Bearer $TOKEN" \
  -H "Content-Type: application/json" \
  -H "Idempotency-Key: demo-bell-001" \
  --data-binary @request.json
# Use the Location returned by the preceding request.
OP="$BASE/v1/operations/op-bell-001"
curl -H "Authorization: Bearer $TOKEN" "$OP"
# Poll according to Retry-After; fetch after SUCCEEDED.
curl -H "Authorization: Bearer $TOKEN" "$OP/result"
\end{lstlisting}

The final result (obtained from the associated \api{/result} resource) returns counts, the number of samples, the effective execution mode, and provenance. The format allows the consumer to recreate a histogram without embedding presentation in the service contract. The expected ideal distribution is $P(00)=P(11)=1/2$; a finite sample normally differs from that expectation. A client can use the statistical information or additional measurements to judge whether the result is suitable for its intended purpose.

\section{Illustrative Service Examples}
\label{sec:examples}

We illustrate the proposed approach using integer factorization and route optimization, which have been used in earlier studies of quantum services (Section~\ref{sec:background}). The examples show the functional contract, profile, invocation and result semantics. They are deliberately small and simulator-oriented. They illustrate service engineering, not a demonstration of physical-QPU performance or quantum advantage. Numerical examples are independently checkable domain outputs; the representative API messages are illustrative and are not measurements from a live service. Beyond these examples, graph-based medication simulation and pharmacogenetic platforms illustrate further application domains for hybrid quantum capabilities \cite{medication,pharmacogenetic}.

\subsection{Integer factorization service}
\label{sec:factor}

The input of the \api{integer-factorization} service is an integer expressed as a decimal string, avoiding limitations of client-side JSON number precision. Its purpose is to return nontrivial factors whose product equals the input. Shor's algorithm \cite{shor} combines quantum order-finding with classical post-processing. For the educational instance $N=15$, choose $a=2$. The period is $r=4$, since $2^4\equiv1\pmod{15}$, yielding
\[
\gcd(2^{r/2}-1,15)=3, \quad
\gcd(2^{r/2}+1,15)=5.
\]
The client can verify the returned factors directly, without implementing order-finding. The illustrative profile is restricted to this small case, uses an ideal simulation of the order-finding logic and does not claim to implement scalable modular arithmetic or fault-tolerant execution. A general physical realization would require a different profile and a resource assessment.

\begin{lstlisting}[caption={Factorization service request body (POST to /v1/services/integer-factorization/invocations).}]
{
  "serviceVersion": "1.0.0",
  "input": {"n": "15"},
  "execution": {
    "profile": "shor-order-demo-v1",
    "mode": "ideal-simulator",
    "parameters": {"shots": 1024},
    "fallbacks": [],
    "limits": {"maxTotalShots": 1024, "maxAttempts": 1},
    "qualityTarget": {"criterion": "nontrivial-product"}
  }
}
\end{lstlisting}
\begin{lstlisting}[caption={Illustrative result of a successful factorization. Usage values describe an example run configuration, not measured provider billing.}]
{
  "operationId": "op-factor-001",
  "outcome": "SATISFIED",
  "value": {"n": "15", "factors": ["3", "5"]},
  "quality": {"metric": "nontrivial-product", "satisfied": true},
  "execution": {
    "profile": "shor-order-demo-v1",
    "mode": "ideal-simulator", "physicalQpuUsed": false
  },
  "usage": {"physicalShots": 0, "simulatorShots": 1024}
}
\end{lstlisting}

A nontrivial product is a verifiable postcondition: both factors are strictly between 1 and $N$, and their product is $N$. If the procedure cannot obtain valid factors under the limits, the service reports an inconclusive outcome rather than asserting that the number is prime. The simulated instance does not establish practical factorization performance for cryptographic-size integers.

\subsection{Route optimization service}

The \api{route-optimization} service accepts a set of cities, a depot, a distance matrix, and the unit of distance. Its result is a closed tour that visits each city once and returns to the depot. A hybrid implementation may use QAOA \cite{qaoa}. The broader problem of vehicle fleet route optimization is also motivating research on hybrid quantum applications.

For the four-city example, let $A$ be the fixed depot and let $x_{i,t}$ be a binary variable indicating whether city $i\in\{B,C,D\}$ is visited at position $t\in\{1,2,3\}$. A nine-variable formulation uses the energy
\[
E(x)=C(x)+\lambda\left[
\sum_i\left(\sum_t x_{i,t}-1\right)^2+
\sum_t\left(\sum_i x_{i,t}-1\right)^2
\right],
\]
where $C(x)$ includes the distances between consecutive cities and the edges to and from the depot. The two penalty families enforce one position per city and one city per position. In this example a penalty of $\lambda=200$ is sufficient to separate feasible tours from infeasible binary assignments with nonnegative distances: every feasible tour costs less than 200, while any violated constraint adds at least 200. This is not a universal penalty choice. Substituting $x=(1-Z)/2$ allows an appropriate diagonal cost Hamiltonian to be constructed. A variational loop can optimize circuit parameters classically before sampling and decoding candidate solutions.

\begin{lstlisting}[caption={Route optimization service request body (POST to /v1/services/route-optimization/invocations).}]
{
  "serviceVersion": "1.0.0",
  "input": {
    "cities": ["A","B","C","D"], "depot": "A", "unit": "km",
    "distances": [[0,10,15,20],[10,0,35,25],
                  [15,35,0,30],[20,25,30,0]]
  },
  "execution": {
    "profile": "qaoa-tsp-demo-v1",
    "mode": "ideal-simulator",
    "parameters": {"shots": 1024, "p": 2},
    "fallbacks": [],
    "limits": {"maxTotalShots": 1024,
               "maxAttempts": 1, "maxClassicalEvaluations": 216},
    "qualityTarget": {"criterion": "feasible-tour"}
  }
}
\end{lstlisting}

In the illustrative simulator profile, the variational optimizer may evaluate the objective exactly from the state vector, with no training shots; the maximum 1024 shots are allocated to final sampling. When moving to a physical device, objective estimation generally requires measurements for each optimizer step, so the profile and resource budget must be redesigned. The result shown below demonstrates the contractual distinction between feasibility and optimality. For the given distances, enumeration of the six permutations verifies that the minimum distance is 80 km. The route $A\to C\to D\to B\to A$ has that distance. This establishes the reference optimum only for this small instance; it is not evidence that QAOA has found an optimum in general.

\begin{lstlisting}[caption={Illustrative route result. The classical enumeration certifies the optimum of the toy instance, not the general quantum algorithm.}]
{
  "operationId": "op-tsp-001",
  "outcome": "SATISFIED",
  "value": {
    "route": ["A","C","D","B","A"], "distance": 80, "unit": "km"
  },
  "quality": {
    "metric": "feasible-tour", "satisfied": true,
    "referenceOptimum": 80, "referenceMethod": "enumeration"
  },
  "execution": {
    "profile": "qaoa-tsp-demo-v1",
    "mode": "ideal-simulator", "physicalQpuUsed": false
  }
}
\end{lstlisting}

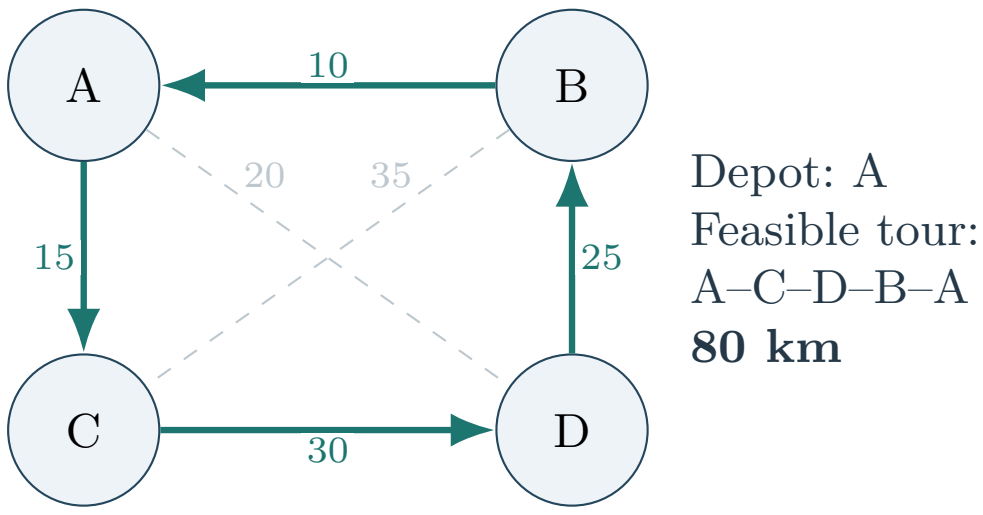
\begin{figure}[H]
\centering
\begin{tikzpicture}[scale=.95]
\node[component,circle,minimum size=10mm,inner sep=1pt] (A) at (0,2.4) {A};
\node[component,circle,minimum size=10mm,inner sep=1pt] (B) at (3.4,2.4) {B};
\node[component,circle,minimum size=10mm,inner sep=1pt] (C) at (0,0) {C};
\node[component,circle,minimum size=10mm,inner sep=1pt] (D) at (3.4,0) {D};
\draw[teal,very thick,-{Latex}] (A)--node[lab,left]{15}(C);
\draw[teal,very thick,-{Latex}] (C)--node[lab,below]{30}(D);
\draw[teal,very thick,-{Latex}] (D)--node[lab,right]{25}(B);
\draw[teal,very thick,-{Latex}] (B)--node[lab,above]{10}(A);
\draw[navy!30,dashed] (A)--node[lab,near start,above right]{20}(D);
\draw[navy!30,dashed] (B)--node[lab,near start,above left]{35}(C);
\node[anchor=west,text=ink,align=left,font=\small] at (4.1,1.2) {Depot: A\\Feasible tour:\\A--C--D--B--A\\\textbf{80 km}};
\end{tikzpicture}
\caption{Four-city TSP example. The highlighted edges form the illustrative route. The diagonal alternatives are included to show the full distance matrix.}
\label{fig:route}
\end{figure}

In a real implementation, the result must additionally provide actual sample counts, rejected candidates, optimizer evaluations, backend and artifact identifiers, and consumed resources. Evaluating a solution against a classical reference is not equivalent to silently replacing it with that reference. Any authorized fallback must be disclosed. The consumer can thus integrate the result into a classical application without confusing the source or quality of the solution.

\section{Conclusion and Research Opportunities}
\label{sec:discussion}

The reference model shows how existing service engineering technology can provide a practical entry point for SOQ while exposing its current limitations. OpenAPI, durable state, deployment automation and classical messaging already address many interaction concerns. The hard problems arise when the execution and delivery of a service depend on resources whose performance, availability, cost, and output quality vary. They also arise when classical abstractions do not describe the semantics of quantum results sufficiently well.

Several research directions follow. First, interoperable execution profiles need shared vocabularies for the constraints of different computational models and for uncertainty-aware results. Creating such abstractions requires comparison of provider capabilities and testing their semantic preservation, rather than simply agreeing on an HTTP endpoint. Second, hybrid orchestration requires predictive models of service time and quality, placement strategies, and mechanisms that replan under changing backend conditions without hiding the resulting costs or deviations from the user's intent. Third, governance requires composable quality and pricing descriptors that can distinguish estimates from enforceable commitments and attribute consumption when physical resources are shared.

A further opportunity is the development of reusable software patterns and automated conformance tests for quantum services. A service test suite should cover the domain contract, profile compatibility, operation lifecycle, idempotency, cancellation, quality semantics, and resource accounting. Evaluation should measure the overhead of the service abstraction, the correctness of decoded results, and the impact of provider changes. The QSE research agendas and SOQ discussion reviewed in Section~\ref{sec:background} provide a basis for these research challenges. Their resolution requires collaboration between software engineers, hardware/runtime specialists, quantum algorithm designers, and domain experts. This collaboration also requires workforce development informed by studies of training supply and demand \cite{workforce}, practical quantum-programming education \cite{teaching}, and courses designed for ICT professionals \cite{ictcourse}.

The proposed contract and architecture are reference-level contributions. They are not a production platform or an assertion of end-to-end conformance for the tools cited in this report. Neither a fully deployed HTTP service nor physical execution was established as part of this report. Future validation should implement the same contract for multiple models and provider environments, publish versioned artifacts, compare classical and quantum execution, and study how the service can be integrated into real systems under measurable cost and quality requirements.

Therefore, this technical report has provided a practical definition, a reference architecture, an execution profile, a publication process, and an invocation and result protocol that explicitly handles long-running computation and uncertainty. The examples demonstrate how the same service-level concepts can support distinct domain capabilities. By distinguishing logical services, execution infrastructure, and the evidence of a particular run, the model provides a basis for engineering interoperable hybrid applications and for future research on quality, governance, and platform independence.

%
%
%
\bibliographystyle{splncs04}
\bibliography{references}

\appendix
\section{Illustrative OpenAPI 3.1.1 Contract}
\label{app:openapi}
The following compact contract defines the Bell sampler's invocation and operation-status endpoints, and the result endpoint. It illustrates how a service-specific schema can be associated with an operational profile. The manifest in Listing~\ref{lst:manifest1} can be attached at document level. This is a specification example, not a deployed endpoint or a completed production API. A full realization would additionally describe discovery, cancellation, authorization scopes, problem details, provenance schemas, and all profile-specific constraints introduced in the main text.

\begin{lstlisting}[caption={Illustrative OpenAPI contract. The URL uses a reserved example domain.},label={lst:manifest1}]
openapi: 3.1.1
info:
  title: Bell sampling quantum service
  version: 1.0.0
servers:
  - url: https://quantum.example.org/v1
security:
  - bearerAuth: []
paths:
  /services/bell-sampler/invocations:
    post:
      operationId: invokeBell
      parameters:
        - name: Idempotency-Key
          in: header
          required: true
          schema: {type: string}
      requestBody:
        required: true
        content:
          application/json:
            schema:
              $ref: '#/components/schemas/BellRequest'
      responses:
        '202':
          description: Operation accepted
          headers:
            Location:
              schema: {type: string}
            Retry-After:
              schema: {type: integer, minimum: 0}
          content:
            application/json:
              schema:
                $ref: '#/components/schemas/Operation'
        '400': {description: Invalid input}
        '409': {description: Conflicting idempotency key}
  /operations/{id}:
    parameters:
      - $ref: '#/components/parameters/OperationId'
    get:
      operationId: getOperation
      responses:
        '200':
          description: Current operation state
          content:
            application/json:
              schema:
                $ref: '#/components/schemas/Operation'
        '404': {description: Unknown or inaccessible operation}
  /operations/{id}/result:
    parameters:
      - $ref: '#/components/parameters/OperationId'
    get:
      operationId: getResult
      responses:
        '200':
          description: Sample counts and execution metadata
          content:
            application/json:
              schema:
                $ref: '#/components/schemas/BellResult'
        '409': {description: Result unavailable}
components:
  securitySchemes:
    bearerAuth: {type: http, scheme: bearer}
  parameters:
    OperationId:
      name: id
      in: path
      required: true
      schema: {type: string}
  schemas:
    BellRequest:
      type: object
      required: [serviceVersion, input, execution]
      properties:
        serviceVersion: {const: "1.0.0"}
        input: {type: object, maxProperties: 0}
        execution:
          type: object
          required: [profile, mode, parameters, fallbacks, limits]
          properties:
            profile: {const: bell-ideal-v1}
            mode: {const: ideal-simulator}
            parameters:
              type: object
              required: [shots]
              properties:
                shots: {type: integer, minimum: 1, maximum: 1024}
            fallbacks: {type: array, maxItems: 0}
            limits:
              type: object
              required: [maxTotalShots, maxAttempts]
              properties:
                maxTotalShots: {type: integer, minimum: 1, maximum: 1024}
                maxAttempts: {const: 1}
    Operation:
      type: object
      required: [operationId, state, revision]
      properties:
        operationId: {type: string}
        state:
          enum: [ACCEPTED, PLANNING, QUEUED, RUNNING,
                 POSTPROCESSING, SUCCEEDED, FAILED,
                 CANCELLED, EXPIRED]
        revision: {type: integer, minimum: 1}
    BellResult:
      type: object
      required: [operationId, outcome, value, execution, usage]
      properties:
        operationId: {type: string}
        outcome: {enum: [SATISFIED, INCONCLUSIVE]}
        value:
          type: object
          required: [counts]
          properties:
            counts:
              type: object
              propertyNames: {pattern: '^[01]{2}$'}
              additionalProperties: {type: integer, minimum: 0}
        execution:
          type: object
          required: [profile, mode, physicalQpuUsed]
          properties:
            profile: {const: bell-ideal-v1}
            mode: {const: ideal-simulator}
            physicalQpuUsed: {const: false}
        usage:
          type: object
          required: [simulatorShots, physicalShots]
          properties:
            simulatorShots: {type: integer, minimum: 0}
            physicalShots: {const: 0}
\end{lstlisting}
Runtime validation is still required: e.g., the requested number of shots must not exceed the overall shot budget, and measurement counts must be consistent with recorded sample consumption. The JSON Schema alone does not enforce these cross-field relationships.

\end{document}